\documentclass[twocolumn,amsmath,amssymb,aps,prl]{revtex4}

\usepackage{upgreek} 
\usepackage{epsfig, amsmath,amsfonts, amssymb,graphicx,amsthm,color}
\usepackage{mathtools}
\usepackage{dcolumn}
\usepackage{bm}
\usepackage{rotating}
\usepackage{units} 
\usepackage{amssymb}
\usepackage{sidecap}

\begin{document}

\title{Photoelectron helical dichroism in multiphoton and strong-field ionization of chiral molecules}
\author{Debobrata Rajak$^{1}$, Letizia Fede$^{2}$, Charleen Amaro$^{2}$, Arjun Nayak$^{1}$, Dominique Descamps$^{2}$, St\'ephane Petit$^{2}$, Stefan Haessler$^{3}$, Baptiste Fabre$^{2}$, Val\'erie Blanchet$^{2}$, Bernard Pons$^{2}$,  Yann Mairesse$^{2}$}
\affiliation{$^1$ ELI ALPS, The Extreme Light Infrastructure ERIC, Wolfgang Sandner u. 3., 6728 Szeged, Hungary.}
\affiliation{$^{2}$ Universit\'e de Bordeaux -- CNRS -- CEA, CELIA, UMR5107, Talence, France}
\affiliation{$^{3}$ Laboratoire d’Optique Appliquée (LOA), CNRS, Ecole polytechnique, ENSTA, Institut Polytechnique de Paris, Palaiseau, France}

\date{\today}

\begin{abstract}
The spin angular momentum of light has been used to distinguish the mirror images of chiral molecules for more than a century, through circular dichroism measurements. Over the past few years, the possibility to achieve enantiosensitivity using a different property of light beams -- orbital angular momentum -- has emerged. In this work, we investigate the interaction of gas-phase enantiopure chiral molecules with a femtosecond laser beam carrying spin- and orbital-angular momentum (OAM). Specifically, we measure the photoelectron angular distribution resulting from the multiphoton or strong-field ionization of enantiopure fenchone. We find that both the ionization probability and electron angular distributions depend on the OAM, producing photoelectron helical dichroisms reaching the $\%$ range, regardless of the chirality of the target. In the strong-field regime, a clear influence of the OAM on the chiral response is observed: the enantiosensitive forward/backward asymmetry in the electron distribution along the laser propagation direction, related to the well-known photoelectron circular dichroism effect, is found to depend on the relative signs of the spin and angular momenta of the ionizing radiation. 
\end{abstract}
\maketitle

The influence of the spin angular momentum (SAM) of light in photoionization of chiral molecules is well established. Left- and right-handed circularly polarized light produce different ionization yields in single-photon ionization \cite{turchini2004,daly2020}, resonance-enhanced multiphoton ionization \cite{boesl2006,kroner2011,boesl2013}, and in strong-field single- and double-ionization \cite{begin2020} of enantiopure chiral molecules. This photoionization circular dichroism originates from the interplay of magnetic and electric interactions. Chirality also affects the photoelectron angular distribution (PAD), leading to a forward/backward asymmetry along the light propagation direction, which reverses with the handedness of the molecule or the helicity of the ionizing radiation. This phenomenon, referred to as PhotoElectron Circular Dichroism (PECD) \cite{ritchie1976,powis2000}, is a pure electric-dipole effect and leads to remarkably large chirosensitive signals, in the 10$\%$ range. It exists in single-photon \cite{bowering2001}, multiphoton \cite{lux2012,lehmann2013} and strong-field ionization \cite{beaulieu2016} (see \cite{nahon2015,sparling2025} for reviews). 

The role of the orbital angular momentum (OAM) of light has been significantly less investigated. In the hard X-ray range, an enantiosensitive Helical Dichroism (HD) (up to $\sim 5\%$) was measured in a disordered powder sample of metal-organic molecular complexes \cite{rouxel2022}. In the optical domain, HDs were observed in chiral crystals \cite{jain2024} and nanoscale chiral systems such as nanoparticle aggregates \cite{brullot2016} or chiral molecular nanoassemblies \cite{jin2026}, but not in molecular gases. In non-linear absorption signals of liquid chiral molecules \cite{begin2022}, the transmission of circularly polarized light carrying OAM was found to depend on the sign of the OAM, but not on the handedness of the circular polarization. In the gas phase, the influence of OAM in the strong-field ionization of atoms and molecules was recently investigated \cite{begin2025}, revealing a spectacular influence of OAM in tunnel-ionization rates from linearly polarized laser pulses when the phase singularity was spatially offset from the center of the beam. No influence of the handedness of the laser polarization or chirality of the target was observed. Lastly, a strong chirosensitive HD in ion yields was very recently reported in the strong-field ionization of camphor molecules by circularly polarized infrared beams \cite{venugopal2026}. 

In this letter, we investigate the combined influence of SAM and OAM in the multiphoton and strong-field ionization of chiral molecules. Switching the ellipticity of the ionizing field, at fixed OAM, is found to alter both the photoionization probability and angular distribution, independently of the chirality of the target.
When the SAM and OAM are simultaneously switched, an enantiosensitive response is observed in the strong-field ionization regime, as a modification of the forward/backward asymmetry along the light propagation axis. These results demonstrate that the electron scattering off a chiral potential in a field carrying OAM and SAM is sensitive to both angular momenta.

\begin{figure*}
	\centering
	\includegraphics[width=\linewidth]{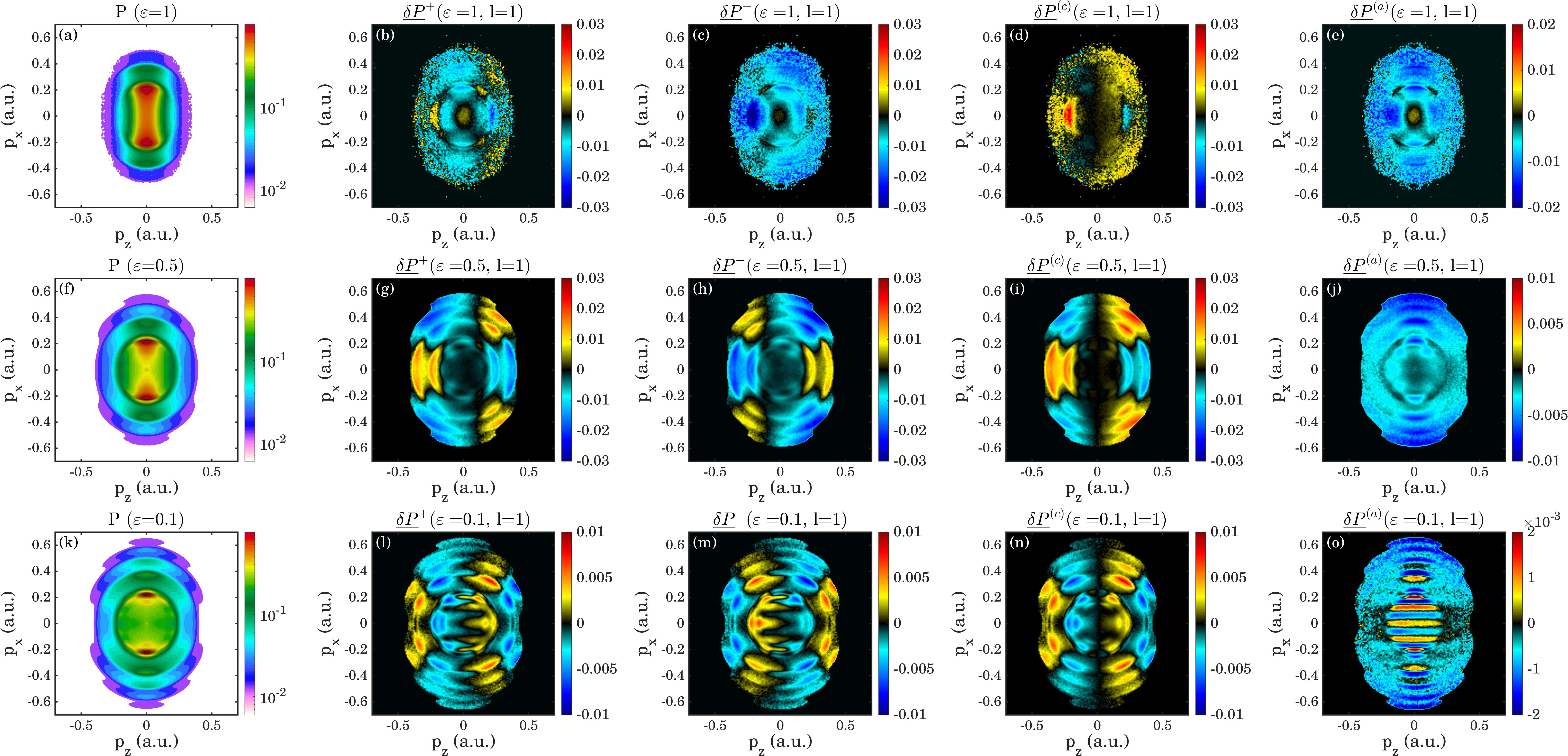} 
	\caption{Above-threshold ionization in (+/-) fenchone molecules by 1030 nm laser pulses at $3\times 10^{12}$ W\,cm$^{-2}$, carrying spin and orbital angular momentum. (a,f,k) 2D projection of the 3D photoelectron angular distribution, measured in a VMI spectrometer, as a function of laser ellipticity $\varepsilon$. The distributions are symmetrized along $p_x$ and $p_z$, averaged over opposite enantiomers, $l$ and $\varepsilon$, and normalized. (b,g,l) Normalized photoelectron elliptical dichroism measured in (+)-fenchone, with a beam carrying an OAM $l=1$, as a function of $\varepsilon$, as defined in Eq. 3. (c,h,m) Same measurement in (-)-fenchone. (d,i,n) Chiral part and (e,j,o) achiral part of the PEELD signal, as defined in eq. 4 and 6.}
	\label{FigATI}
\end{figure*}

In our experiment we focused 140 fs laser pulses at 1030 nm, propagating along the $z$ axis, onto enantiopure fenchone molecules inside a velocity map imaging (VMI) spectrometer (see End Matter for details). The VMI measured 2D projections $P(p_x,p_z)$ of the 3D PAD as a function of the laser ellipticity $\varepsilon$, set by a quarter waveplate, and OAM topological charge $l=\pm1$, set by a spiral phase plate switched between $l=1$ and $l=-1$ by using an all-reflective analog of the Dove prism \cite{gonzalez2006}. In PECD measurements, the photoelectron yield is generally assumed to be independent of the helicity of the light. The photoelectron images recorded at opposite ellipticities are thus normalized. Here, such a normalization would hide the potential influence of SAM and OAM on the photoionization yield. We thus chose to normalize the images by their ellipticity-averaged value, meaning we assume that the photoelectron signal summed over all ellipticities remains constant. This enables us to reveal the combined influence of OAM and SAM on the photoionization probability, but prevents us from detecting possible enantiosensitive, SAM-independent changes of the photoionization yield, such as the ones reported by \cite{venugopal2026}.

Figure \ref{FigATI} (a,f,k) show the projected PADs obtained using circularly ($\varepsilon=1$) and elliptically ($\varepsilon=0.5$ and $\varepsilon=0.1$) polarized pulses at $3\times 10^{12}$ W/cm$^{2}$, i.e. in the multi-photon ionization regime. The PADs are averaged over opposite helicities, OAMs, and enantiomers, symmetrized along $p_x$ and $p_z$, and their maximum is normalized to 1. The distributions are made of concentric rings, corresponding to above-threshold ionization (ATI) peaks. As the polarization state evolves from circular to $\varepsilon=0.1$, the number of ATI peaks increases, reflecting the increase of the laser electric field. The first ring shows angular modulations at $\varepsilon=0.1$, which are the signature of quantum interference between multiple pathways leading to the same photoelectron momentum \cite{paulus2000,faria2020}. 

To investigate the combined influence of SAM and OAM on the PAD, we compare the signals obtained at opposite ellipticities, at a fixed OAM, by calculating the Photoelectron Elliptical Dichroism (PEELD) signal \cite{comby2018a} as : 
\begin{equation}
\delta P^{(\pm)}(\varepsilon,l)=P^{(\pm)}(\varepsilon,l)-P^{(\pm)}(-\varepsilon,l)
\end{equation}
where $(\pm)$ designates the enantiomer. The ellipticity is defined as positive when the laser field rotates clockwise when viewed from the source, which corresponds to a positive SAM \cite{clarke1974}. Mirror symmetry imposes that the same projection of the PAD is obtained in one enantiomer, at a given $\varepsilon$ and $l$, as in the opposite enantiomer at opposite angular momenta: $P^{(\pm)}(\varepsilon,l)=P^{(\mp)}(-\varepsilon,-l)$ and $P^{(\pm)}(-\varepsilon,l)=P^{(\mp)}(\varepsilon,-l)$. Consequently, the PEELD defined in Eq. 1 can also be extracted via a second differential procedure, combining measurements performed at opposite $l$ for opposite enantiomers, thereby eliminating possible experimental artifacts, such as imperfect polarization, OAM mirroring, or enantiomeric purity:
\begin{equation}
\delta P^{(\pm)}(\varepsilon,l)=\frac{1}{2}\left[\delta P^{(\pm)}(\varepsilon,l) - \delta P^{(\mp)}(\varepsilon,-l) \right]
\end{equation}
We normalize the distribution by the average signal: 
\begin{equation}
\underline{\delta P}^{(\pm)}(\varepsilon,l)=\frac{2\delta P^{(\pm)}(\varepsilon,l)}{P^{(\pm)}(\varepsilon,l)+P^{(\pm)}(-\varepsilon,l)}
\end{equation}

Figure \ref{FigATI} shows the evolution of $\underline{\delta P}^{(+)}(\varepsilon,l=1)$ and  $\underline{\delta P}^{(-)}(\varepsilon,l=1)$ with ellipticity. In the absence of OAM ($l=0$ case), the PEELD is known to be antisymmetric along the light propagation axis \cite{comby2018a}, like PECD \cite{ritchie1976,powis2000,bowering2001,lux2012}. Here this is clearly not the case. In circular polarization ($\varepsilon=1$), the PEELD is purely negative in ($-$)-fenchone (Fig. \ref{FigATI}(c)), and peaks at $\approx -3\%$ around $(p_x,p_z)=(0,0.25)$ atomic units (a.u.). When the ellipticity decreases, positive lobes appear in the PEELD (Fig. \ref{FigATI}(h)). At $\varepsilon=0.1$ (Fig. \ref{FigATI}(m)), the signal is almost antisymmetric along $p_z$ at high electron momenta, but the central part of the image depicts a jigsaw pattern alternating positive and negative areas. The influence of the OAM in the photoionization process can also be observed by comparing the signals recorded in opposite enantiomers. When $l=0$, the PEELD measured in one enantiomer is the opposite of the PEELD measured in the mirror enantiomer: $\delta P^{(+)}(\varepsilon,l=0)=-\delta P^{(-)}(\varepsilon,l=0)$ \cite{lux2015,miles2017,comby2018a}. Here this is not the case: $\delta P^{(+)}(\varepsilon,l=1)\neq -\delta P^{(-)}(\varepsilon,l=1)$. For instance at $\varepsilon=0.5$, the PEELD is zero along the $p_z\approx0.1$ a.u. vertical line in (+)-fenchone (Fig. \ref{FigATI}(g)) but nonzero in ($-$)-fenchone (Fig. \ref{FigATI}(h)), where it instead vanishes along the $p_z\approx-0.1$ a.u. vertical line. A similar trend is also observed for $\varepsilon=1$, albeit with reduced visibility. If the PEELDs from opposite enantiomers are not opposite, this implies that a non-zero PEELD persists in a racemic mixture or in non-chiral species. 

Subtracting the measurements in opposite enantiomers provides the chirosensitive signal: 
\begin{align}
\delta P^{(c)}(\varepsilon,l)&=\frac{1}{2}\left[\delta P^{(\pm)}(\varepsilon,l) - \delta P^{(\mp)}(\varepsilon,l) \right]\\
&=\frac{1}{2}\left[\delta P^{(\pm)}(\varepsilon,-l) - \delta P^{(\mp)}(\varepsilon,-l) \right]
\end{align}
By construction, this enantiodifferential PEELD is insensitive to the sign of the OAM. The normalized enantiodifferential PEELD distributions $\underline{\delta P}^{(c)}$ are shown in Fig. \ref{FigATI}(d,i,n). They are almost perfectly forward/backward antisymmetric, except in circular polarization where the signal is noisy, probably because of a lower photoelectron yield. 

The achiral part of the PEELD can be obtained by averaging the measurements in opposite enantiomers: 
\begin{align}
\delta P^{(a)}(\varepsilon,l)&=\frac{1}{2}\left[\delta P^{(\pm)}(\varepsilon,l) + \delta P^{(\mp)}(\varepsilon,l) \right]\\
&=\frac{1}{2}\left[\delta P^{(\pm)}(\varepsilon,l) - \delta P^{(\pm)}(\varepsilon,-l) \right] \label{deltaP_a}\\
&=\frac{1}{2}\left[\delta P^{(\mp)}(\varepsilon,l) - \delta P^{(\mp)}(\varepsilon,-l) \right]
\end{align}
This achiral quantity reflects the influence of OAM on the PEELD, and can be defined as a Photoelectron Helical Dichroism (PEHD). This PEHD is here by symmetry identical in opposite enantiomers, and as such not chirosensitive. 
The results, normalized by the average PAD, are shown in Fig. \ref{FigATI}(e,j,o). The PEHD is up/down and forward/backward symmetric at all ellipticities. In circular polarization, it is overall negative, reaching around $-2\%$. It shows a weak central positive lobe at low momentum and two nodes around $45^\circ$ from the laser polarization plane (defined by $p_z=0$). Integrating the momentum distribution shows that for a circularly polarized field carrying OAM, photoionization is more probable (by 2$\%$ for fenchone ionized by 1030 nm pulses) when the SAM and OAM are opposite ($\varepsilon=1, l=1$) than when they have the same sign ($\varepsilon=1, l=-1$) , regardless of the enantiomer.

As the ellipticity decreases, the PEHD decreases to the $1\%$ range. The PEHD distribution peaks more negatively around $p_z=0$: the PAD is more sharply peaked in the polarization plane when OAM and SAM are opposite. At $\varepsilon=0.1$, the PEHD is lowered by almost one order of magnitude compared to the circular case. It shows horizontal fringes with alternating signs. This demonstrates the sensitivity of the quantum interference pattern, observed in the PAD in Fig. \ref{FigATI}(k), to the orbital angular momentum of light: the OAM imprints an additional phase between the two interfering electron wavepackets, which shifts the interference fringes.

\begin{figure*}
	\centering
	\includegraphics[width=\linewidth]{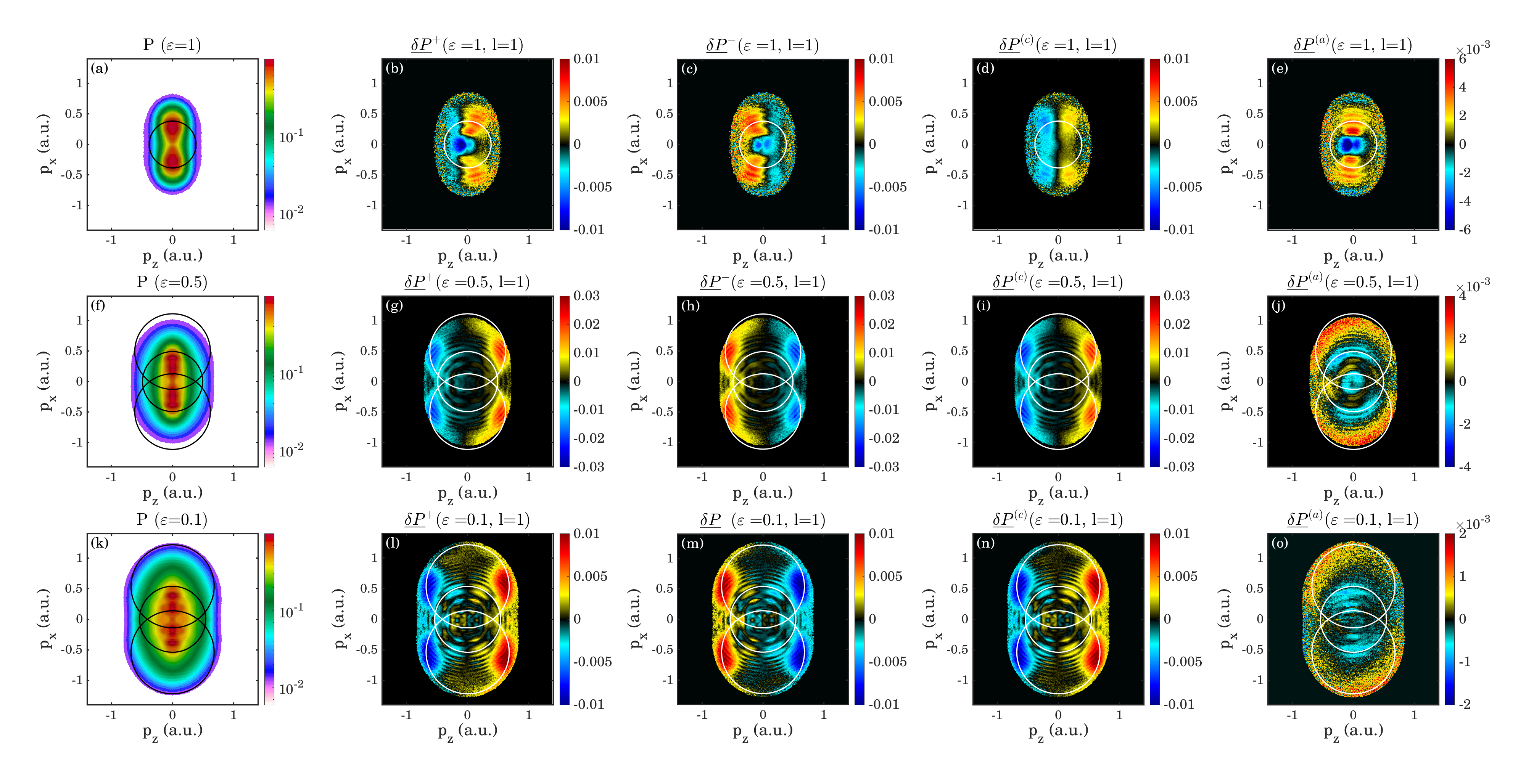} 
	\caption{Strong-field ionization of fenchone molecules by 1030 nm laser pulses at $2\times 10^{13}$ W/cm$^{2}$, carrying spin and orbital angular momentum. (a,f,k) 2D projection of the 3D PAD, measured in a VMI spectrometer, as a function of laser ellipticity $\varepsilon$. The distributions are symmetrized along $p_x$ and $p_z$. (b,g,l) Normalized photoelectron elliptical dichroism measured in (+)-fenchone, with a beam carrying an OAM $l=1$, as a function of $\varepsilon$. (c,h,m) Same measurement in ($-$)-fenchone. (d,i,n) Chiral part and (e,j,o) achiral part of the PEELD signal.}
	\label{FigSF}
\end{figure*}

To further explore the sensitivity of photoionization to OAM and SAM, we increased the laser intensity to reach the non-adiabatic tunnel-ionization regime. Figure \ref{FigSF} shows the PAD recorded at $2\times10^{13}$ W/cm$^{2}$ (Keldysh parameter $\gamma\approx 1.5$). When the laser pulses are circularly polarized, the PAD is made of two lobes, maximizing around $p_x=\pm 0.25$ a.u.. In this regime, the electrons are released in the continuum by tunneling through the potential barrier lowered by the laser field, before being accelerated \cite{lewenstein1994}. The maximum momentum of the electrons is determined by the maximum kinetic energy they can gain from the laser field, which is classically 2U$_\mathrm{p}$ where U$_\mathrm{p}$ is the ponderomotive potential. This classical maximum momentum is depicted as a circle centered on the origin in Fig. \ref{FigSF}. In practice, the momentum distribution in circular polarization extends beyond this limit, as can be seen in Fig. \ref{FigSF}(a). This is due to the non-adiabaticity of the tunneling process, which gives an extra kick to the electron exiting the potential barrier \cite{pfeiffer2012,beaulieu2024}. As the laser ellipticity diminishes, the distribution extends to higher momenta, reaching 1.25 a.u. at $\varepsilon=0.1$. The high energy electrons are produced by elastic collisions with the ionic core \cite{paulus1994,becker2018}, and end up within the circles depicted in Fig. \ref{FigSF}, with a maximum  kinetic energy of 10U$_\mathrm{p}$.

Figure \ref{FigSF} shows the PEELDs recorded in opposite enantiomers of fenchone at different ellipticities, as well as the resulting chiral and achiral differential signals  $\delta P^{(c)}$ and $\delta P^{(a)}$. The enantiodifferential PEELD $\delta P^{(c)}$ is very similar in shape and magnitude to what was observed in recent measurements using Gaussian ($l=0$) laser beams \cite{rajak2024}. The PEHD ($\delta P^{(a)}$, Fig. \ref{FigSF}(e,j,o)) is weaker than the one measured at lower intensity (Fig. \ref{FigATI}).  In elliptical polarization (Fig. \ref{FigSF}(j)), it consists of two contributions with opposite signs, that can be assigned to direct and rescattered electrons. The central part is dominated by electrons escaping the ionic potential without recollision. It shows a negative PEHD, in good agreement with the measurements at lower intensity (Fig. \ref{FigATI}(j)). The outer part, which corresponds to electrons having experienced a recollision with their parent ion, shows a positive PEHD. The opposite influence of OAM on these two parts of the photoelectron spectrum is remarkable. 

\begin{figure}
	\centering
	\includegraphics[width=\linewidth]{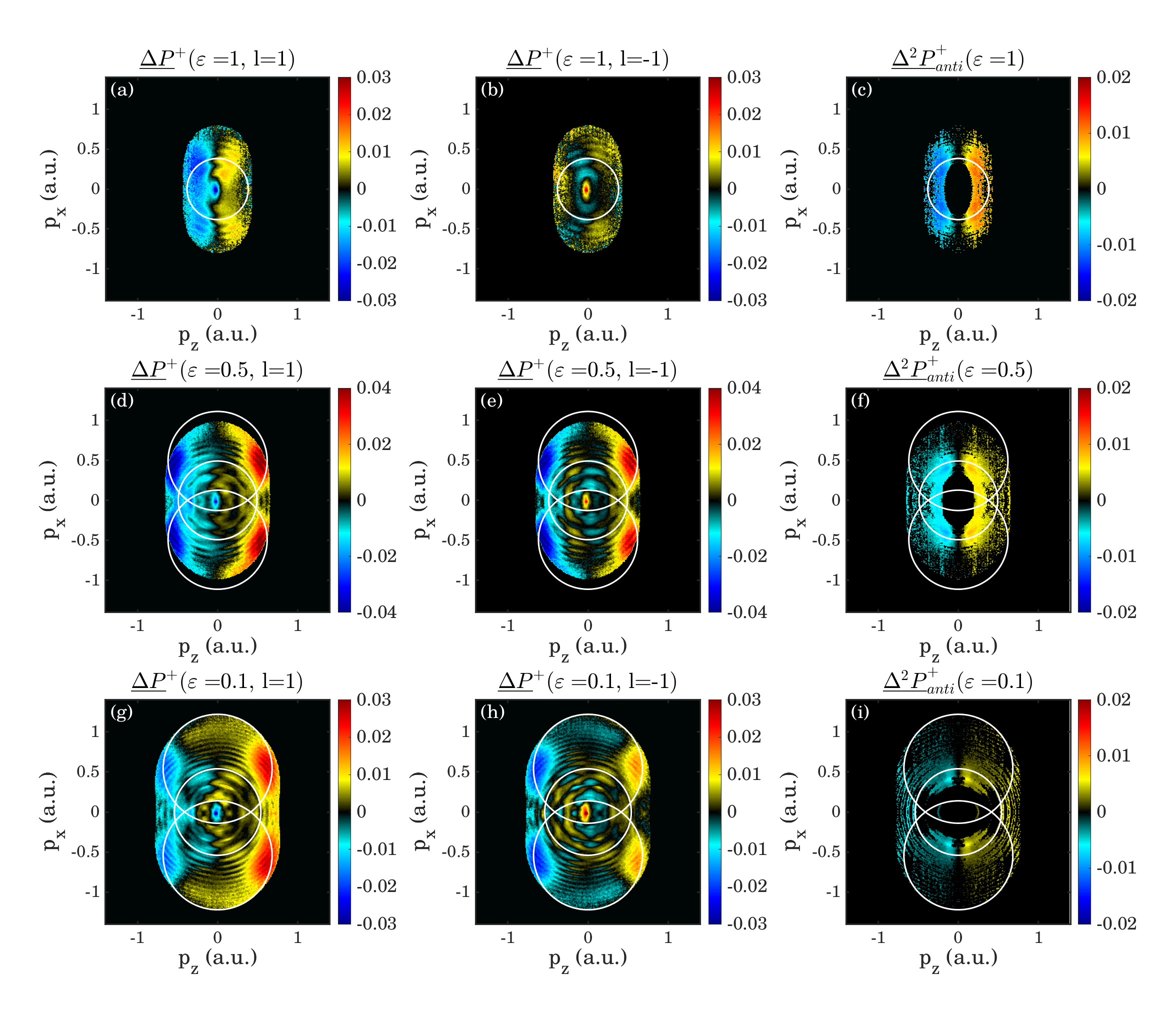} 
	\caption{Normalized photoelectron double dichroism measured in the strong-field ionization of (+)-fenchone molecules by 1030 nm laser pulses at $2\times 10^{13}$ W/cm$^{2}$, with same sign (a,d,g) or opposite (b,e,h) SAM and OAM. The difference between PEDD obtained with same sign and opposite angular momenta is shown in (c,f,i), with a mask applied to set $\underline{\Delta^2 P_{anti}}$ to zero in areas where the error bars exceed its absolute value.}
	\label{FigSFDelta}
\end{figure}

The quantities plotted in Fig. \ref{FigATI} and Fig. \ref{FigSF} do not enable us to reveal the potential combined influence of molecular chirality and OAM in the photoionization process, since they are either insensitive to OAM ($\delta P^{(c)}$) or to chirality ($\delta P^{(a)}$). We thus need to build new chirosensitive observables, by subtracting momentum distributions obtained at different OAM \textit{and} SAM, to extract a photoelectron double dichroism (PEDD):
\begin{align}
\Delta P^{(\pm)}(\varepsilon,l)&=P^{(\pm)}(\varepsilon,l)-P^{(\pm)}(-\varepsilon,-l)\\
&= - \left( P^{(\mp)}(\varepsilon,l) - P^{(\mp)}(-\varepsilon,-l) \right)\\
&=\frac{1}{2}\left[ \left( P^{(\pm)}(\varepsilon,l)-P^{(\pm)}(-\varepsilon,-l) \right) \right. \\
  &\left. - \left( P^{(\mp)}(\varepsilon,l) - P^{(\mp)}(-\varepsilon,-l) \right) \right]
\end{align} 
The PEDDs obtained when SAM and OAM have the same sign or are opposite are shown in Fig. \ref{FigSFDelta}. They differ significantly. For instance at $\varepsilon=0.5$, when the OAM and SAM have the same sign (Fig. \ref{FigSFDelta}(d)), more electrons are ejected forward ($p_z>0$) than backward ($p_z<0$), over the whole distribution. By contrast, when the OAM is reversed (Fig. \ref{FigSFDelta}(e)), an area with opposite forward/backward asymmetry appears in the ($\left|p_x\right|<0.7$, $\left|p_z\right|<0.2$) zone. The OAM is thus able to reverse the enantiosensitive forward/backward asymmetry in the photoionization process. This effect can be quantified by differentiating the two distributions, to obtain:
\begin{equation}
\Delta^2 P^{(\pm)}(\varepsilon)=\Delta P^{(\pm)}(\varepsilon,1)-\Delta P^{(\pm)}(\varepsilon,-1)
\end{equation}
We calculate this quantity for 9 independent sets of measurements, symmetrize it along the $x$ axis and antisymmetrize it along the light propagation axis to obtain $\Delta^2 P_{anti}$. We perform an analysis of the 9 measurements to obtain the average value and the 90$\%$ confidence interval using Student's statistics. We apply a mask to the resulting normalized momentum distribution $\underline{\Delta^2 P_{anti}}$, to set the signal to zero in areas where the error bar is larger than the measured dichroism. The results demonstrate that the OAM has a significant influence on the chirosensitive forward/backward asymmetric electron scattering leading to PECD (Fig. \ref{FigSFDelta}(c)) and PEELD (Fig. \ref{FigSFDelta}(f,i)). No such influence is visible at the lower laser intensity used in Fig. \ref{FigATI}, as shown in the End Matter.

We can draw several conclusions from our study: (i) the photoionization probability of fenchone is higher when the OAM and SAM are opposite; (ii) the OAM induces modifications of the PAD and a shift of the electron scattering phase; (iii) the resulting PEHD strongly depends on the laser ellipticity, and maximizes in circular polarization; (iv) in the strong-field regime, direct and rescattered electrons show opposite PEHDs and (v) the chirosensitive forward/backward asymmetry in the PAD produced by same sign or opposite OAM and SAM is different.  An interplay of OAM and SAM was recently observed in a two-photon, two-color experiment, in which the photoionization of helium by a circularly polarized extreme ultraviolet beam was dressed by a circularly polarized infrared laser beam carrying OAM \citep{deninno2020,watzel2022}. Remarkably large PEHDs were reported, up to $7.5\%$, due to the favorable geometry of the experiment, in which the XUV beam was tightly focused to restrict the interaction to the vicinity of the singularity of the infrared beam. On the other hand, Duan \textit{et al.} \cite{duan2026} theoretically demonstrated that in single-photon ionization, the photoelectron distribution does not depend on the total angular momentum of light when the molecules are uniformly distributed across the transverse plane. How can PEHD emerge in our single-color experiment, where the signal is integrated over the whole beam profile? In the End Matter section, we show that the key element is the non-linear nature of the light-matter interaction, which makes the appearance of PEHD possible beyond the electric dipole approximation. This calls for additional theoretical and experimental studies to establish the combined influence of SAM, OAM and molecular chirality on the different steps of the multiphoton and strong-field ionization process -- resonant transitions \cite{lux2012,watzel2022}, tunneling \cite{bloch2021,begin2025}, and continuum electron dynamics \cite{deninno2020}.

We thank Ephrem Mairesse for experimental support, Franck Blais, Rodrigue Bouillaud, Romain Delos, Nikita Fedorov and Laurent Merzeau for technical assistance, and Samuel Beaulieu, Etienne Brasselet, Chris Sparling, Dave Townsend, Thierry Ruchon and Jérémy Rouxel for fruitful discussions. 
This work is part of the ULTRAFAST and TORNADO projects of PEPR LUMA and was supported by the French National Research Agency, under grants ANR-21-CE30-038-01 (Shotime), ANR-22-CE30-0005-01 (BANDITO), ANR-24-CE92-0039 (CACTUS), and as a part of the France 2030 program, under grants ANR-23-EXLU-0002 and ANR-23-EXLU-0004. We acknowledge the financial support of the IdEx University of Bordeaux / Grand Research Program ``GPR LIGHT". The research leading to these results has received funding from LASERLAB-EUROPE [PID:27541] (grant agreement no. 871124, European Union’s Horizon 2020 research and innovation programme). The ELI ALPS project (GINOP-2.3.6-15-2015-00001) is supported by the European Union and co-financed by the European Regional Development Fund. This project has received funding from European Union's Horizon Europe research and innovation programme under the Marie Skłodowska-Curie grant HORIZON-MSCA-2024-DN-01 101226887 - TRILOGY. Views and opinions expressed are however those of the authors only and do not necessarily reflect those of the European Union. Neither the European Union nor the granting authority can be held responsible for them. 

\bibliographystyle{unsrt}
\bibliography{biblio.bib}

\begin{thebibliography}{10}

\bibitem{turchini2004}
S.~Turchini, N.~Zema, G.~Contini, G.~Alberti, M.~Alagia, S.~Stranges,
  G.~Fronzoni, M.~Stener, P.~Decleva, and T.~Prosperi.
\newblock Circular dichroism in photoelectron spectroscopy of free chiral
  molecules: {{Experiment}} and theory on methyl-oxirane.
\newblock {\em Physical Review A}, 70(1):014502, July 2004.

\bibitem{daly2020}
Steven Daly, Fr{\'e}d{\'e}ric Rosu, and Val{\'e}rie Gabelica.
\newblock Mass-resolved electronic circular dichroism ion spectroscopy.
\newblock {\em Science}, 368(6498):1465--1468, June 2020.

\bibitem{boesl2006}
Ulrich {Boesl von Grafenstein} and Alexander Bornschlegl.
\newblock Circular {{Dichroism Laser Mass Spectrometry}}: {{Differentiation}}
  of 3-{{Methylcyclopentanone Enantiomers}}.
\newblock {\em ChemPhysChem}, 7(10):2085--2087, 2006.

\bibitem{kroner2011}
Dominik Kr{\"o}ner.
\newblock Chiral {{Distinction}} by {{Ultrashort Laser Pulses}}: {{Electron
  Wavepacket Dynamics Incorporating Magnetic Interactions}}.
\newblock {\em J. Phys. Chem. A}, 115(50):14510--14518, 2011.

\bibitem{boesl2013}
Ulrich Boesl, Alexander Bornschlegl, Christoph Log{\'e}, and Katharina Titze.
\newblock Resonance-enhanced multiphoton ionization with circularly polarized
  light: Chiral carbonyls.
\newblock {\em Analytical and Bioanalytical Chemistry}, 405(22):6913--6924,
  February 2013.

\bibitem{begin2020}
Jean-Luc B{\'e}gin, Maye Alsaawy, and Ravi Bhardwaj.
\newblock Chiral discrimination by recollision enhanced femtosecond laser mass
  spectrometry.
\newblock {\em Scientific Reports}, 10(1):14074, August 2020.

\bibitem{ritchie1976}
Burke Ritchie.
\newblock Theory of the angular distribution of photoelectrons ejected from
  optically active molecules and molecular negative ions.
\newblock {\em Phys. Rev. A}, 13(4):1411--1415, April 1976.

\bibitem{powis2000}
Ivan Powis.
\newblock Photoelectron circular dichroism of the randomly oriented chiral
  molecules glyceraldehyde and lactic acid.
\newblock {\em The Journal of Chemical Physics}, 112(1):301--310, 2000.

\bibitem{bowering2001}
N.~B{\"o}wering, T.~Lischke, B.~Schmidtke, N.~M{\"u}ller, T.~Khalil, and
  U.~Heinzmann.
\newblock Asymmetry in {{Photoelectron Emission}} from {{Chiral Molecules
  Induced}} by {{Circularly Polarized Light}}.
\newblock {\em Physical Review Letters}, 86(7):1187--1190, February 2001.

\bibitem{lux2012}
Christian Lux, Matthias Wollenhaupt, Tom Bolze, Qingqing Liang, Jens
  K{\"o}hler, Cristian Sarpe, and Thomas Baumert.
\newblock Circular {{Dichroism}} in the {{Photoelectron Angular Distributions}}
  of {{Camphor}} and {{Fenchone}} from {{Multiphoton Ionization}} with
  {{Femtosecond Laser Pulses}}.
\newblock {\em Angewandte Chemie International Edition}, 51(20):5001--5005,
  2012.

\bibitem{lehmann2013}
C.~Stefan Lehmann, N.~Bhargava Ram, Ivan Powis, and Maurice H.~M. Janssen.
\newblock Imaging photoelectron circular dichroism of chiral molecules by
  femtosecond multiphoton coincidence detection.
\newblock {\em The Journal of Chemical Physics}, 139(23):234307, December 2013.

\bibitem{beaulieu2016}
S.~Beaulieu, A.~Ferr{\'e}, R.~G{\'e}neaux, R.~Canonge, D.~Descamps, B.~Fabre,
  N.~Fedorov, F.~L{\'e}gar{\'e}, S.~Petit, T.~Ruchon, V.~Blanchet, Y.~Mairesse,
  and B.~Pons.
\newblock Universality of photoelectron circular dichroism in the
  photoionization of chiral molecules.
\newblock {\em New Journal of Physics}, 18(10):102002, 2016.

\bibitem{nahon2015}
Laurent Nahon, Gustavo~A. Garcia, and Ivan Powis.
\newblock Valence shell one-photon photoelectron circular dichroism in chiral
  systems.
\newblock {\em Journal of Electron Spectroscopy and Related Phenomena}, 204,
  Part B:322--334, October 2015.

\bibitem{sparling2025}
Chris Sparling and Dave Townsend.
\newblock Two decades of imaging photoelectron circular dichroism: from first
  principles to future perspectives.
\newblock {\em Physical Chemistry Chemical Physics}, 27(6):2888--2907, 02 2025.

\bibitem{rouxel2022}
J{\'e}r{\'e}my~R. Rouxel, Benedikt R{\"o}sner, Dmitry Karpov, Camila Bacellar,
  Giulia~F. Mancini, Francesco Zinna, Dominik Kinschel, Oliviero Cannelli,
  Malte Oppermann, Cris Svetina, Ana Diaz, J{\'e}r{\^o}me Lacour, Christian
  David, and Majed Chergui.
\newblock Hard {{X-ray}} helical dichroism of disordered molecular media.
\newblock {\em Nature Photonics}, 16(8):570--574, August 2022.

\bibitem{jain2024}
Ashish Jain, Jean-Luc B{\'e}gin, Paul Corkum, Ebrahim Karimi, Thomas Brabec,
  and Ravi Bhardwaj.
\newblock Intrinsic dichroism in amorphous and crystalline solids with helical
  light.
\newblock {\em Nature Communications}, 15(1):1350, February 2024.

\bibitem{brullot2016}
Ward Brullot, Maarten~K. Vanbel, Tom Swusten, and Thierry Verbiest.
\newblock Resolving enantiomers using the optical angular momentum of twisted
  light.
\newblock {\em Science Advances}, 2(3):e1501349, March 2016.

\bibitem{jin2026}
Yusheng Jin, Xinghao Wang, Zhijie Xia, Xiaoxu Rao, Xiaomei Chen, Kaixuan Li,
  Yucheng Jiang, Jiaru Chu, Dong Wu, Cheng-Wei Qiu, and Jincheng Ni.
\newblock Multidimensional helical dichroism from a chiral molecular
  nanoassembly.
\newblock {\em Nature Communications}, 17(1):1829, January 2026.

\bibitem{begin2022}
Jean-Luc B{\'e}gin, Ashish Jain, Andrew Parks, Felix Hufnagel, Paul Corkum,
  Ebrahim Karimi, Thomas Brabec, and Ravi Bhardwaj.
\newblock Nonlinear helical dichroism in chiral and achiral molecules.
\newblock {\em Nature Photonics}, pages 1--7, November 2022.

\bibitem{begin2025}
Jean-Luc B{\'e}gin, Ebrahim Karimi, Paul Corkum, Thomas Brabec, and Ravi
  Bhardwaj.
\newblock Orbital angular momentum control of strong-field ionization in atoms
  and molecules.
\newblock {\em Nature Communications}, 16(1):2467, March 2025.

\bibitem{venugopal2026}
Haritha Venugopal, Parishkrith Aravind, Angitha Sajeevan, Sanket Sen, Abhisek
  Sinha, Sucharita Giri, Gopal Dixit, Ram Gopal, and Vandana Sharma.
\newblock Enhanced chiral discrimination in mass spectrometry with orbital
  angular momentum beams.
\newblock {\em Science Advances}, 12(23):eaec6549, June 2026.

\bibitem{gonzalez2006}
N.~Gonz{\'a}lez, G.~{Molina-Terriza}, and J.~P. Torres.
\newblock How a {{Dove}} prism transforms the orbital angular momentum of a
  light beam.
\newblock {\em Optics Express}, 14(20):9093--9102, October 2006.

\bibitem{paulus2000}
G.~G. Paulus, F.~Grasbon, A.~Dreischuh, H.~Walther, R.~Kopold, and W.~Becker.
\newblock Above-threshold ionization by an elliptically polarized field:
  Interplay between electronic quantum trajectories.
\newblock {\em Physical Review Letters}, 84(17):3791--3794, 2000.

\bibitem{faria2020}
C.~Figueira de~Morisson Faria and A.~S. Maxwell.
\newblock It is all about phases: Ultrafast holographic photoelectron imaging.
\newblock {\em Reports on Progress in Physics}, 83(3):034401, January 2020.

\bibitem{comby2018a}
A.~Comby, E.~Bloch, C.~M.~M. Bond, D.~Descamps, J.~Miles, S.~Petit, S.~Rozen,
  J.~B. Greenwood, V.~Blanchet, and Y.~Mairesse.
\newblock Real-time determination of enantiomeric and isomeric content using
  photoelectron elliptical dichroism.
\newblock {\em Nature Communications}, 9(1):5212, December 2018.

\bibitem{clarke1974}
David Clarke.
\newblock Nomenclature of {{Polarized Light}}: {{Elliptical Polarization}}.
\newblock {\em Applied Optics}, 13(2):222--224, February 1974.

\bibitem{lux2015}
Christian Lux, Matthias Wollenhaupt, Cristian Sarpe, and Thomas Baumert.
\newblock Photoelectron {{Circular Dichroism}} of {{Bicyclic Ketones}} from
  {{Multiphoton Ionization}} with {{Femtosecond Laser Pulses}}.
\newblock {\em ChemPhysChem}, 16(1):115--137, January 2015.

\bibitem{miles2017}
J.~Miles, D.~Fernandes, A.~Young, C.~M.~M. Bond, S.~W. Crane, O.~Ghafur,
  D.~Townsend, J.~S{\'a}, and J.~B. Greenwood.
\newblock A new technique for probing chirality via photoelectron circular
  dichroism.
\newblock {\em Analytica Chimica Acta}, 984:134--139, September 2017.

\bibitem{lewenstein1994}
M.~Lewenstein, {\relax Ph}.~Balcou, M.~{\relax Yu}. Ivanov, Anne L'Huillier,
  and P.~B. Corkum.
\newblock Theory of high-harmonic generation by low-frequency laser fields.
\newblock {\em Physical Review A}, 49(3):2117--2132, March 1994.

\bibitem{pfeiffer2012}
A.~N. Pfeiffer, C.~Cirelli, A.~S. Landsman, M.~Smolarski, D.~Dimitrovski, L.~B.
  Madsen, and U.~Keller.
\newblock Probing the longitudinal momentum spread of the electron wave packet
  at the tunnel exit.
\newblock {\em Phys. Rev. Lett.}, 109:083002, Aug 2012.

\bibitem{beaulieu2024}
S.~Beaulieu, S.~Larroque, D.~Descamps, B.~Fabre, S.~Petit, R.~Ta{\"i}eb,
  B.~Pons, and Y.~Mairesse.
\newblock Strong-field ionization of chiral molecules with bicircular laser
  fields: {{Sub-barrier}} dynamics, interference, and vortices.
\newblock {\em Physical Review A}, 110(1):013103, July 2024.

\bibitem{paulus1994}
G.~G. Paulus, W.~Nicklich, Huale Xu, P.~Lambropoulos, and H.~Walther.
\newblock Plateau in above threshold ionization spectra.
\newblock {\em Physical Review Letters}, 72(18):2851--2854, May 1994.

\bibitem{becker2018}
W.~Becker, S.~P. Goreslavski, D.~B. Milo{\v s}evi{\'c}, and G.~G. Paulus.
\newblock The plateau in above-threshold ionization: The keystone of
  rescattering physics.
\newblock {\em Journal of Physics B: Atomic, Molecular and Optical Physics},
  51(16):162002, July 2018.

\bibitem{rajak2024}
Debobrata Rajak, Sandra Beauvarlet, Omer Kneller, Antoine Comby, Raluca
  Cireasa, Dominique Descamps, Baptiste Fabre, Jimena~D. Gorfinkiel, Julien
  Higuet, St{\'e}phane Petit, Shaked Rozen, Hartmut Ruf, Nicolas Thir{\'e},
  Val{\'e}rie Blanchet, Nirit Dudovich, Bernard Pons, and Yann Mairesse.
\newblock Laser-{{Induced Electron Diffraction}} in {{Chiral Molecules}}.
\newblock {\em Physical Review X}, 14(1):011015, February 2024.

\bibitem{deninno2020}
Giovanni De~Ninno, Jonas W{\"a}tzel, Primo{\v z}~Rebernik Ribi{\v c}, Enrico
  Allaria, Marcello Coreno, Miltcho~B. Danailov, Christian David, Alexander
  Demidovich, Michele Di~Fraia, Luca Giannessi, Klavs Hansen, {\v S}pela Kru{\v
  s}i{\v c}, Michele Manfredda, Michael Meyer, Andrej Miheli{\v c}, Najmeh
  Mirian, Oksana Plekan, Barbara Ressel, Benedikt R{\"o}sner, Alberto Simoncig,
  Simone Spampinati, Matija Stupar, Matja{\v z} {\v Z}itnik, Marco Zangrando,
  Carlo Callegari, and Jamal Berakdar.
\newblock Photoelectric effect with a twist.
\newblock {\em Nature Photonics}, 14(9):554--558, 2020.

\bibitem{watzel2022}
Jonas W{\"a}tzel, Primo{\v z} Rebernik~Ribi{\v c}, Marcello Coreno, Miltcho~B.
  Danailov, Christian David, Alexander Demidovich, Michele Di~Fraia, Luca
  Giannessi, Klavs Hansen, {\v S}pela Kru{\v s}i{\v c}, Michele Manfredda,
  Michael Meyer, Andrej Miheli{\v c}, Najmeh Mirian, Oksana Plekan, Barbara
  Ressel, Benedikt R{\"o}sner, Alberto Simoncig, Simone Spampinati, Matija
  Stupar, Matja{\v z} {\v Z}itnik, Marco Zangrando, Carlo Callegari, Jamal
  Berakdar, and Giovanni De~Ninno.
\newblock Light-{{Induced Magnetization}} at the {{Nanoscale}}.
\newblock {\em Physical Review Letters}, 128(15):157205, April 2022.

\bibitem{duan2026}
Jiahao Duan, Maomao Gong, Yongjun Cheng, and Song~Bin Zhang.
\newblock Twisted-{{Driven Photoionization}} of {{Aligned Chiral Molecules}}:
  {{Signatures}} of {{Circular}} and {{Helical Dichroism}}.
\newblock {\em The Journal of Physical Chemistry A}, 130(28):5395--5405, July
  2026.

\bibitem{bloch2021}
E.~Bloch, S.~Larroque, S.~Rozen, S.~Beaulieu, A.~Comby, S.~Beauvarlet,
  D.~Descamps, B.~Fabre, S.~Petit, R.~Ta{\"i}eb, A.~J. Uzan, V.~Blanchet,
  N.~Dudovich, B.~Pons, and Y.~Mairesse.
\newblock Revealing the {{Influence}} of {{Molecular Chirality}} on
  {{Tunnel-Ionization Dynamics}}.
\newblock {\em Physical Review X}, 11(4):041056, December 2021.

\bibitem{peshkov2017}
A.~A. Peshkov, D.~Seipt, A.~Surzhykov, and S.~Fritzsche.
\newblock Photoexcitation of atoms by laguerre-gaussian beams.
\newblock {\em Phys. Rev. A}, 96:023407, Aug 2017.

\end{thebibliography}

\newpage

\section{End Matter: }
\subsection{Experimental details}
The experiments were performed at CELIA using the Blastbeat Yb laser system (Tangerine Short Pulse, Amplitude), delivering 140 fs, 1030 nm pulses at 166 kHz with 50 W average power.  The SAM was controlled by a zero-order quarter waveplate mounted on a direct-drive rotation stage. The beam was focused in a Velocity Map Imaging (VMI) spectrometer, where it ionized enantiopure fenchone molecules. The photoelectron momentum distribution was projected by an electrostatic lens onto a set of dual micro-channel plates followed by a P46 phosphor screen, imaged by a CMOS camera. Following the approach introduced in \cite{comby2018a}, we performed a continuous modulation of the polarization state by rotating the quarter waveplate at constant speed (9$^\circ$/s, defining the modulation frequency of the polarization $f_0$) while filming the phosphor screen (250 ms exposure per image with no dead time, 2000 images in total, corresponding to 50 full scans of the polarization state). The resulting data was Fourier-transformed and filtered to reconstruct the evolution of the 2D projection $P(p_x,p_z)$ of the 3D photoelectron momentum distribution  as a function of the laser ellipticity $\varepsilon$.  

The OAM of the laser beam was set by inserting a spiral phase plate (SPP) imprinting a $2\pi$ azimuthal shift with 16 discrete steps, resulting in a topological charge $l=1$. To avoid the risk of misalignment of the plate when switching the OAM, we kept the SPP fixed and introduced an ``OAM-switcher" in the laser beam, by inserting 3 or 4 mirrors between the SPP and the quarter waveplate while keeping the optical path length similar. This is an all-reflective analog of the Dove prism commonly used to switch OAM beams \cite{gonzalez2006}. An active beam pointing stabilizer was used to ensure that the laser focus position in the VMI remained fixed throughout the experiment. For the multiphoton experiment, we performed 15 sets of 4 consecutive measurements, with $l=+1$, $l=-1$, in $(+)$-fenchone and in  $($-$)$-fenchone. We averaged the 15 sets to extract the projected PAD corresponding to each configuration $P(\varepsilon,l)^{(\pm)}$. For the strong-field experiment, 9 sets of 4 consecutive measurements were conducted. 

\subsection{Photoelectron Double Dichroism in the multiphoton regime}
\begin{figure}
	\centering
	\includegraphics[width=0.6\linewidth]{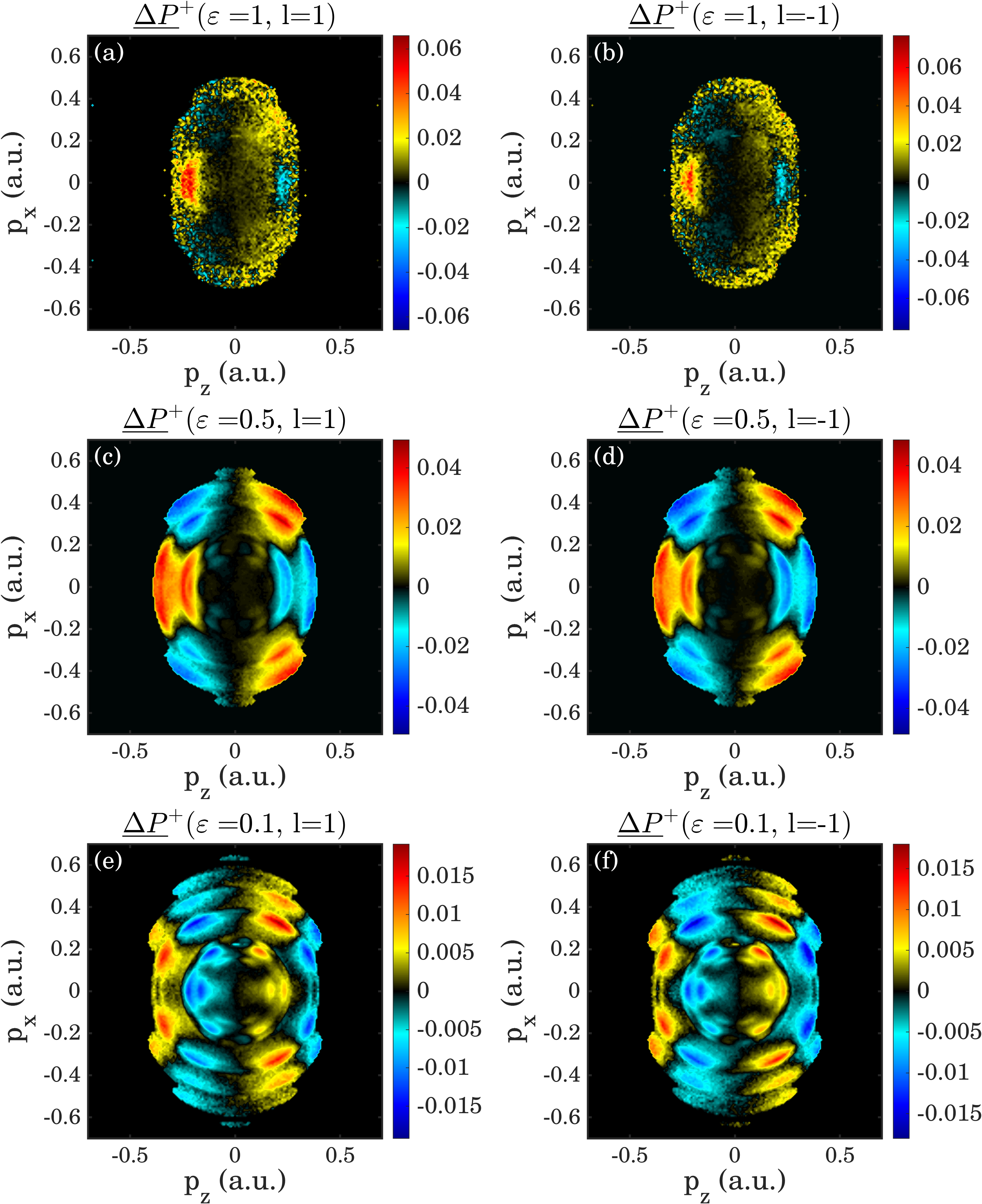} 
	\caption{Normalized photoelectron double dichroism measured in the above-threshold ionization of (+)-fenchone molecules by 1030 nm laser pulses at $3\times 10^{12}$ W/cm$^{2}$, with same sign (a,c,e) or opposite (b,d,f) SAM and OAM. }
	\label{FigATIDelta}

\end{figure}

Figure \ref{FigATIDelta} shows the evolution of the normalized PEDD distributions $\underline{\Delta P}^{(+)}(\varepsilon,l=1)$ and  $\underline{\Delta P}^{(+)}(\varepsilon,l=-1)$ with $\varepsilon$. The two sets of distributions are very similar. No statistically significant difference between the two PEDDs can be extracted. The total angular momentum of the light does not significantly influence the chirosensitive electron scattering in multiphoton ionization. 

\subsection{Theoretical investigation of PAD sensitivity to TAM and OAM}
Duan \textit{et al.} \cite{duan2026} recently showed that the PAD resulting from one-photon ionization of chiral molecules by Bessel beams is insensitive to the total angular momentum (TAM) of 
the incoming light if the target is randomly and uniformly distributed in the infinite ($x,y$) plane perpendicular to the light propagation direction. The PAD becomes sensitive to the
TAM provided the interaction region is restricted across the transverse plane. Here, we do not use Bessel beams but rather employ Laguerre-Gauss (LG) beams carrying well defined TAM 
$l+\sigma$, where $l$ is the OAM and $\sigma$ is the SAM. We thus start by checking whether the conclusions of Duan \textit{et al.} hold in this case, before extending the study to the multi-photon case.

We consider the vector potential of a LG beam of frequency $\omega$ and waist $w_0$, whose expression in the Lorentz gauge reads for OAM $l=\pm 1$:
\begin{equation*}
{\bf A}^{(l)}_\perp({\bf r},t)=C h(t) (x+ily)e^{-\frac{x^2+y^2}{w_0^2}}{\bf e}_\sigma e^{-i(\omega t-k_z z)}.
\end{equation*}
$k_z$ is the longitudinal wavevector, $h(t)$ is the field envelope, while $C$ is a normalization constant. 
${\bf e}_\sigma=({\bf e_x}+i\sigma {\bf e_y})/\sqrt{1+\sigma^2}$ is the unit polarization vector in the transverse plane, with $\sigma=\pm 1$ for circular polarization. 
We can decompose ${\bf A}^{(l)}_\perp({\bf r},t)$ onto plane waves,
\begin{equation*}
{\bf A}^{(l)}_\perp({\bf r},t)=\int{d{\bf k}_\perp a^{(l)}_\perp ({\bf k}_\perp ) e^{i{\bf k}_\perp\cdot{\bf r}_\perp}{\bf e}_\sigma h(t) e^{-i(\omega t-k_z z)}}
\end{equation*}
with ${\bf k}_\perp=(k_x,k_y)$, by calculating
\begin{eqnarray}
a^{(l)}_\perp ({\bf k}_\perp )&=&\iint{(x+ily)e^{-\frac{x^2+y^2}{w_0^2}}e^{-i(k_x x+k_y y)}dxdy} \nonumber \\
&=&-i\frac {\pi w_0^4}{2}e^{-\frac{w_0^2 k^2_\perp}{4}}k_\perp e^{il\phi_k}. \nonumber
\end{eqnarray}
where $\phi_k=\tan^{-1}(k_y/k_x)$. We then have
\begin{equation*}
{\bf A}^{(l)}_\perp({\bf r},t)= C'\int{d{\bf k}_\perp e^{-\frac{w_0^2 k^2_\perp}{4}}k_\perp e^{il\phi_k}e^{i{\bf k}\cdot{\bf r}}{\bf e}_\sigma h(t) e^{-i\omega t}}
\end{equation*}
where $C'$ includes additional constants with respect to $C$. Transforming this expression to enter the Coulomb gauge where 
${\bf \nabla}\cdot{\bf A}^{(l)}_c({\bf r},t)=0$ \cite{peshkov2017}, we obtain, for plane waves with small opening angles $\theta_k=\cos^{-1}(k_z/k)$,
\begin{equation*}
{\bf A}^{(l)}_c({\bf r},t)=C'\int{d{\bf k}_\perp}e^{-\frac{w_0^2 k^2_\perp}{4}}k_\perp e^{i(l+\sigma)\phi_k}e^{i{\bf k}\cdot{\bf r}}{\bf e}_{{\bf k}\sigma} h(t) e^{-i\omega t}
\end{equation*}
where ${\bf e}_{{\bf k}\sigma}=( e^{-i\sigma\phi_k}{\bf e}_\sigma-\frac{\theta_k}{\sqrt{1+\sigma^2}}{\bf e_z} )$ 
is a unit polarization vector perpendicular to ${\bf k}$. Note that ${\bf e}_{{\bf k}\sigma}$, and therefore ${\bf A}^{(l)}_c({\bf r},t)$, 
include a longitudinal component. Moreover, ${\bf e}_{{\bf k}\sigma}$ does not depend on $l$. 

We then consider single-photon ionization whose amplitude in velocity gauge is 
\begin{equation*}
T_{if} \propto \int^\infty{<\varphi_f|-i{\bf A}^{(l)}_c\cdot{\bf p}|\varphi_i>e^{-i(E_i-E_f)t}dt}
\end{equation*}
where $\varphi_{i,f}$ are the initial and final states with energy $E_i$ and $E_f$, respectively, and ${\bf p}$ is the electron momentum. Let us consider all possible locations 
${\bf b}$ of the target in the transverse ($x,y$) plane. One has
\begin{eqnarray}
T_{if} ({\bf b}) &\propto & \tilde{A}(\omega_{if})\int{ d{\bf k}_\perp e^{-\frac{w_0^2 k^2_\perp}{4}}k_\perp e^{i(l+\sigma)\phi_k}} \times \\
& &<\varphi_f|-i{\bf e}_{{\bf k}\sigma}.{\bf p}e^{i{\bf k}.{\bf r}}|\varphi_i>e^{i{\bf k}.{\bf b}} \nonumber
\end{eqnarray}
where $\tilde{A}(\omega_{fi})$ is the spectral component of the LG field at frequency $\omega_{fi}=E_f-E_i$ and unimportant constants have been omitted. Note that $<\varphi_f|-i{\bf e}_{{\bf k}\sigma}.{\bf p}e^{i{\bf k}.{\bf r}}|\varphi_i>$ includes all orders of the light-matter interaction. 
$e^{i{\bf k}\cdot{\bf b}}=e^{i{\bf k}_\perp\cdot{\bf b}_\perp}$ represents the translation of the origin of the LG beam (in terms of plane waves) to $-{\bf b}$, which is equivalent to the 
translation of the target to $+{\bf b}$ while keeping the origin of the LG beam fixed. The photoelectron angular distribution $P$ is proportional to $\int{d{\bf b}f({\bf b})|T_{if}({\bf b})|^2}$ where $f({\bf b})$ 
stands for the distribution of target locations in the transverse plane. Using 
\begin{equation*}
{\cal I}_{if{\bf k}\sigma}=e^{-\frac{w_0^2 k^2_{\perp}}{4}}<\varphi_f|{\bf e}_{{\bf k}\sigma}\cdot{\bf p}e^{i{\bf k}\cdot{\bf r}}|\varphi_i>
\end{equation*}
 we obtain the PAD: 
\begin{eqnarray}
P &\propto & |\tilde{A}(\omega_{if})|^2 \int{d{\bf k_1}_\perp k_{1\perp} {\cal I}_{if{\bf k_1}\sigma} e^{i(l+\sigma)\phi_{k_1}}} \times  \\
& & \int{d{\bf k_2}_\perp k_{2\perp} {\cal I}^\ast_{if{\bf k_2}\sigma}  e^{-i(l+\sigma)\phi_{k_2}}} \int{d{\bf b}f({\bf b})e^{i({\bf k_1}-{\bf k_2})\cdot{\bf b}}}. \nonumber
\end{eqnarray}
If $f({\bf b})=1$, which is the case of a uniform distribution of target locations, and if the integration on ${\bf b}$ is performed on the whole transverse plane,
\begin{equation}
\int{d{\bf b}f({\bf b})e^{i({\bf k_1}-{\bf k_2})\cdot{\bf b}}}=(2\pi)^2\delta({\bf k_1}-{\bf k_2})
\label{condition1}
\end{equation}
so that, with $\delta({\bf k_1}-{\bf k_2})\propto\delta(k_1- k_2)\delta(\phi_{k_1}-\phi_{k_2})$,
\begin{equation*}
P \propto |\tilde{A}(\omega_{if})|^2 \int{ d{\bf k_1}_\perp |{\cal I}_{if{\bf k_1}\sigma}|^2 k^2_{1_\perp}}
\end{equation*}
which is indeed independent on OAM $l$ and TAM $l+\sigma$, as Duan \textit{et al.} found in the case of Bessel beams. 
The PAD depends on the SAM $\sigma$ through ${\bf e}_{{\bf k_1}\sigma}$ in ${\cal I}_{if{\bf k_1}\sigma}$ as is already the case for a single plane wave 
incoming along $z$ with $\sigma$. Note that restricting $f({\bf b})$ to small $b$'s impedes (\ref{condition1}) to be fulfilled so that the PAD depends on $l$. In that case, PEHD shows up, 
consistently with the experiments of De Ninno \textit{et al.} \cite{deninno2020} and W\"atzel \textit{et al.} \cite{watzel2022}, in which the XUV beam probes a restricted area of the OAM-carrying infrared beam profile. 

In our experiment, a single-color OAM-carrying beam is used and the PEHD could be expected to vanish since the interaction has to be integrated over the whole beam profile. However, we deal with a non-linear ionization process. We thus now go beyond one-photon absorption and consider two-photon ionization, employing a second-order perturbative description of the interaction. The transition amplitude for $\mathbf{b}=0$ reads
\begin{eqnarray}
T_{if} &\propto& -\sum_j \int^\infty{ dt <\varphi_f| {\bf A}^{(l)}_c\cdot{\bf p} |\varphi_j> e^{-i(E_j-E_f)t}} \times \nonumber \\
& & \int^t{ dt' <\varphi_j| {\bf A}^{(l)}_c\cdot{\bf p} |\varphi_i> e^{-i(E_i-E_j)t'}}.
\end{eqnarray}
Considering the target locations and introducing ${\cal J}_{nn'{\bf k}\sigma}=<\varphi_{n'}|{\bf e}_{{\bf k}\sigma}.{\bf p}e^{i{\bf k}.{\bf r}}|\varphi_n>$ and
$g(k_\perp)=k_\perp e^{-\frac{w_0^2 k^2_\perp}{4}}$, we obtain
\begin{eqnarray}
P &\sim& \sum_{j,j'} \tilde{A}_j \tilde{A}^\ast_{j'} \int{d{\bf k_1}_\perp g(k_{1\perp})} \int{d{\bf k_2}_\perp g(k_{2\perp})} \times \nonumber\\
& & {\cal J}_{jf{\bf k_1}\sigma} {\cal J}_{ij{\bf k_2}\sigma} \int{d{\bf k_3}_\perp g(k_{3\perp})} \int{d{\bf k_4}_\perp g(k_{4\perp})} \times \nonumber \\
& & {\cal J}^\ast_{j'f{\bf k_3}\sigma}{\cal J}^\ast_{ij'{\bf k_4}\sigma} e^{i(l+\sigma)(\phi_{k_1}+\phi_{k_2}-\phi_{k_3}-\phi_{k_4})} \times \nonumber \\
& &\int{d{\bf b}f({\bf b})e^{i({\bf k_1}+{\bf k_2}-{\bf k_3}-{\bf k_4})\cdot{\bf b}}} 
\label{expression2}
\end{eqnarray}
where 
\begin{equation*}
\tilde{A}_n=\int^\infty{dt\ h(t) e^{-i(E_n-E_f+\omega)t}}\int^{t}{dt' h(t') e^{-i(E_i-E_n+\omega)t'}}. \nonumber
\end{equation*}
When $f({\bf b})=1$, the integral on ${\bf b}$ in (\ref{expression2}) transforms into
\begin{equation*}
(2\pi)^2\delta(|{\bf k_1}+{\bf k_2}|-|{\bf k_3}+{\bf k_4}|)\delta(\phi_{{\bf k_1}+{\bf k_2}}-\phi_{{\bf k_3}+{\bf k_4}})
\end{equation*}
but $\phi_{{\bf k_1}+{\bf k_2}} \ne \phi_{{\bf k_1}} + \phi_{{\bf k_2}}$ and $\phi_{{\bf k_3}+{\bf k_4}} \ne \phi_{{\bf k_3}} + \phi_{{\bf k_4}}$ in general. Consequently, 
$e^{i(l+\sigma)(\phi_{k_1}+\phi_{k_2}-\phi_{k_3}-\phi_{k_4})}$ does not cancel out in the expression (\ref{expression2}) of the PAD which, therefore, depends on OAM $l$ 
and TAM $l+\sigma$. This gives rise to PEHD, as experimentally observed in the present work where $f({\bf b})=1$ over the whole transverse plane.

\end{document}